# AI-assisted Validation of Inverter-based Resource Dynamic Models: The AIMS Model Quality Testing Framework

**D. BANIK, S. MASSOUMI, Z. MOONEYHAN, S. BALA SUBRAMANIAN**
**Danovo Energy Solutions**
**USA**

## SUMMARY

The rapid growth of inverter-based resources (IBR) has fundamentally changed transmission interconnection studies. As IBRs now dominate interconnection queues across North America, the model quality testing (MQT) process required to validate dynamic models in PSS/E [1] and PSCAD [2] has become a primary interconnection bottleneck. Manual validation is time-intensive and prone to inconsistencies across engineering teams and project cycles. By the end of 2023, over 12,000 active projects representing approximately 2,600 GW of capacity were awaiting interconnection study completion, with a median time-in-queue approaching five years.

This paper presents the Automated Interconnection Management System (AIMS) Model Validation Framework, an artificial intelligence (AI)-assisted validation tool that automates the full MQT test suite required for IBR interconnection approval. The system ingests PSS/E and PSCAD dynamic models and executes tests, including flat start, low-voltage ride-through (LVRT), high-voltage ride-through (HVRT), small voltage and frequency disturbance, system strength, phase angle jump, and multiple frequency step profiles. These tests are aligned with the Electric Reliability Council of Texas’ (ERCOT) MQT requirements [3] and are adaptable to other North American independent system operator (ISO)/regional transmission organization (RTO) frameworks.

The paper describes the system’s functionality: a file-routing layer that separates PSS/E and PSCAD project bundles, an orchestrator that executes both simulators concurrently, a channel-alignment layer that normalizes signal names and point-of-interconnection (POI) scoring, and a multi-agent AI layer comprising a router and specialized comparison, summary, and question-answer sub-agents. The AI layer fuses deterministic numerical metrics (Pearson correlation, normalized root-mean-square (RMS) error, and peak/mean deviation) with a large language model (LLM) interpretive verdict to produce pass/fail decisions with a calibrated confidence score. A methodology walkthrough illustrates the pipeline end-to-end on a representative HVRT scenario, exposing each agent’s input, output, and contribution to the final verdict. The paper concludes with near-term development priorities, including expanded ISO/RTO compatibility and additional generation technology support, along with a discussion of the reproducibility and audit requirements that distinguish acceptable AI use in regulated interconnection studies from generic chatbot deployment.

# INTRODUCTION

There is a dual-model validation problem. Inverter-based resources (IBR), such as utility-scale photovoltaic (PV), Type-III/IV wind, and grid-forming (GFM) battery energy storage, now account for most of the new interconnection-queue capacity across the North American independent system operators (ISO) and regional transmission organizations (RTO). By the end of 2023, over 12,000 active projects representing approximately 2,600 GW of capacity were awaiting interconnection study completion, with a median time-in-queue approaching 5 years [4]. Unlike synchronous machines, IBR dynamics are dominated by vendor-specific firmware, current-limiting controls, and ride-through logic, and behavior under weak-grid and sub-cycle conditions is poorly captured by root-mean-square (RMS) models alone. Standards and regulators have responded: Institute of Electrical and Electronics Engineers (IEEE) Standard 2800-2022 [5] codifies IBR performance at the point of interconnection (POI). North American Electric Reliability Corporation (NERC) Reliability Standards MOD-026 [6] and MOD-027 [7] require validated dynamic models for excitation, governor, and active power and frequency control. Federal Energy Regulatory Commission (FERC) Order No. 901 [8] directs the Electric Reliability Organization to adopt IBR-specific modeling and study practices. Within the Electric Reliability Council of Texas (ERCOT), these requirements are implemented through the model quality testing (MQT) procedure defined in the *ERCOT Planning Guide* [9] and Dynamics Working Group documentation [10], which specifies the test suite, acceptance envelopes, and submission format that every new IBR project must satisfy in both PSS/E [1] and PSCAD [2]. Other ISOs and RTOs apply structurally similar dual-model regimes.

## Why the Model Quality Testing Review Is the Bottleneck

In current practice, MQT review is largely manual: engineers separate vendor-supplied PSS/E and PSCAD archives, configure both simulators, execute the full ERCOT MQT tests, align channel data across the two simulators, and apply per-channel acceptance criteria. In terms of error rate, there is typically 2% steady-state voltage error, 5% active and reactive power deviation, 0.1% frequency deviation, and a correlation no lower than 0.95. The process is time-consuming, reviewer-dependent, and produces audit trails of variable quality. As ERCOT and other ISO queues grow to multi-gigawatt scale, this manual workflow has become a primary contributor to interconnection backlogs and a material constraint on clean energy deployment.

## Contributions

The contributions of this paper are:

- An orchestration architecture that auto-routes mixed PSS/E and PSCAD bundles, executes both simulators concurrently, and persists a fully indexed audit trail.
- A channel-alignment layer that resolves naming, time-base, and POI-preference mismatches between the two simulators without engineer intervention.
- A multi-agent artificial intelligence (AI) design in which deterministic numerical metrics are computed first, and a large language model (LLM) agent operates only on structured evidence, emitting verdicts with a calibrated confidence score and a deterministic fallback when the LLM is unavailable.
- A structured implementation of the MQT test suite together with a methodology walkthrough demonstrating end-to-end pipeline behavior.

# FRAMEWORK OVERVIEW

The Automated Interconnection Management System (AIMS) Model Validation follows the architecture shown in Fig. 1: a developer submits PSS/E and PSCAD model files with a settings configuration; the framework runs the ERCOT-aligned MQT tests against both simulators concurrently; and returns a per-test pass/fail verdict with the underlying reason, annotated channel plots, and a downloadable Microsoft Word or PDF report suitable for inclusion in the interconnection submission package. The design principle is deterministic first, AI second. Every acceptance is grounded in an auditable PSS/E and PSCAD rule check mapped to ERCOT MQT and voltage-ride-through (VRT) guidance. The multi-agent AI layer described is an interpretive layer on top of those checks, not a substitute for them, and AI assistance is opt-in: a reviewer can accept the aggregate verdict, override it from the per-channel deterministic evidence, or run the pipeline with the AI layer disabled entirely.

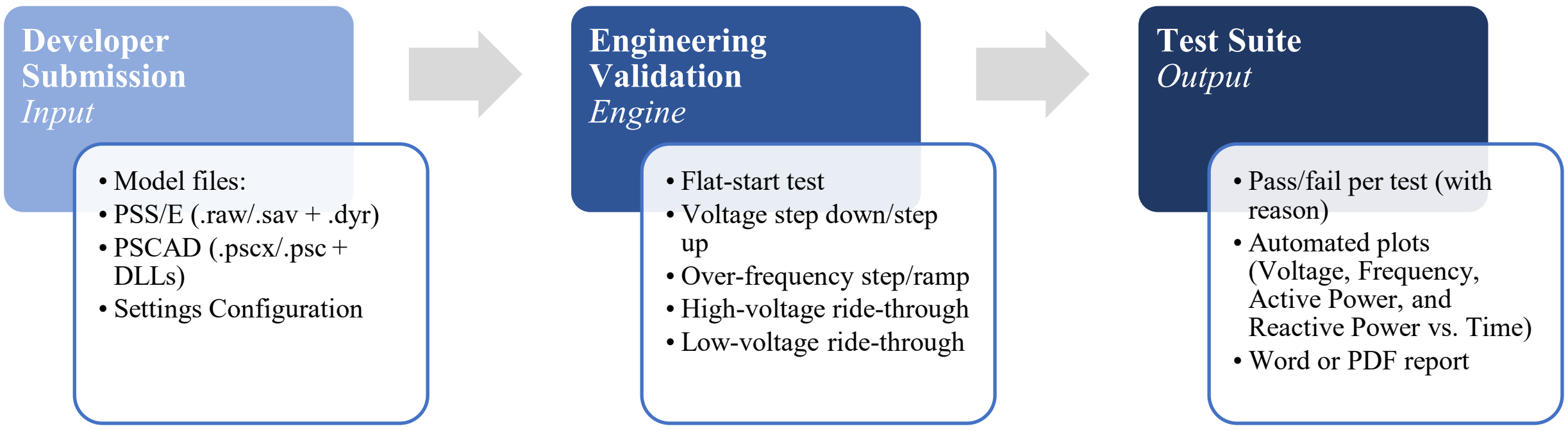

*Fig. 1. Topology of the AIMS MQT framework*

## METHODOLOGY

Each MQT submission proceeds through four sequential stages: (A) channel alignment, (B) deterministic numeric metric computation, (C) multi-agent AI analysis, and (D) verdict and confidence fusion. Stages A and B are fully deterministic, Stage C is the only stage in which the LLM participates, and Stage D bounds the LLM’s influence on the result. The output of these four stages, including the aggregate verdict, per-channel evidence, and agent reasoning, is packaged into a downloadable Word or PDF report suitable for inclusion in the interconnection submission package with human-in-the-loop modifications.

### Stage A: Channel Alignment at the Point of Interconnection

PSS/E and PSCAD identify output channels through incompatible naming conventions, so direct comparison is impossible without an alignment step. The framework normalizes channels from both sources into uniform representation and, within each channel type, selects a single representative pair for comparison using a deterministic scoring heuristic that prefers measurements taken at the POI over those taken inside the plant collection system. The preference encodes the ERCOT MQT requirement that acceptance be evaluated at the POI rather than at internal nodes whose dynamics are vendor-controlled.

### Stage B: Deterministic Numerical Metrics

For each aligned channel pair, the system computes four quantities: maximum absolute deviation, mean absolute deviation, normalized root-mean-square error (RMSE), and Pearson correlation coefficient. Per-channel-type thresholds 2% steady-state voltage error, 5% active and reactive power deviation, 0.1% frequency deviation, and a global correlation floor of 0.95 yield a per-channel pass/fail flag.

### Stage C: Multi-agent Artificial Intelligence Layer

The AI layer is designed around a router-plus-specialists pattern in which a router agent classifies the incoming request and dispatches it to a small set of purpose-built sub-agents, each responsible for a single task within the review. The sub-agents perform interpretation only. They never recompute the Stage B metrics or produce numerical evidence, and each operates under a fixed system prompt with constrained sampling so that identical inputs yield near-identical outputs across runs. The router does not produce verdicts itself, as its role is to ensure that each incoming request is answered by the sub-agent whose scope matches it. The three sub-agent roles are defined as follows:

- A **comparison** role that turns the Stage B metrics and test type into a verdict, confidence score, a natural language reasoning trace, and a list of recommended follow-up actions.

- A **summary** role that condenses the aggregate outcome into a compact technical summary for the audit record.
- A **question-and-answer** role that supports interactive reviewer queries against the same evidence base, so that follow-up questions are answered from the run’s persisted artifacts rather than from a re-read of the raw simulation output.

Each agent’s input and output is persisted against the session identifier. If the underlying LLM call fails or times out, the pipeline falls back to a deterministic verdict computed from the Stage B metrics alone, with the confidence penalized and an explicit indication that LLM was unavailable. The current implementation uses Claude Opus on Amazon Bedrock [11], [12].

## Stage D: Verdict and Confidence Fusion

The final confidence is a weighted blend of LLM-side and numerical-side components (Equation 1):

$$C = 0.6 \cdot C_{\{LLM\}} + 0.4 \cdot C_{\{num\}} \qquad \text{Equation 1}$$

where the numerical confidence combines average correlation, channel-type coverage, and pass ratio in fixed proportions (0.4, 0.3, 0.3). The blend weights are deliberately conservative: a strong LLM verdict that contradicts the deterministic evidence cannot push the final confidence above the level the numerical evidence supports on its own. The fused score is mapped to three discrete levels (>= 0.9 is high, 0.7–0.9 is medium, < 0.7 is low) to support threshold human review.

# RESULTS

To demonstrate the framework end-to-end, the high-voltage ride-through (HVRT) test case was executed against a representative solar plant model supplied in both PSS/E and PSCAD formats. The test exercises the framework’s complete mapping, file routing, parallel simulator execution, channel alignment, deterministic metric computation, and multi-agent AI analysis, and produces the artifacts shown in Figs. Fig. 2–Fig. 9. For the reactive power output, both a passing comparison (Fig. 7) and a failing comparison (Fig. 8) are presented to demonstrate the framework’s behavior under each verdict.

## Submission and Test Configuration

The submission interface (Fig. 2) accepts a single **.zip* archive containing the PSS/E **.sav*/**.dyr* pair and the PSCAD **.pscx* project, with the target ISO selected from a dropdown and an optional session label.

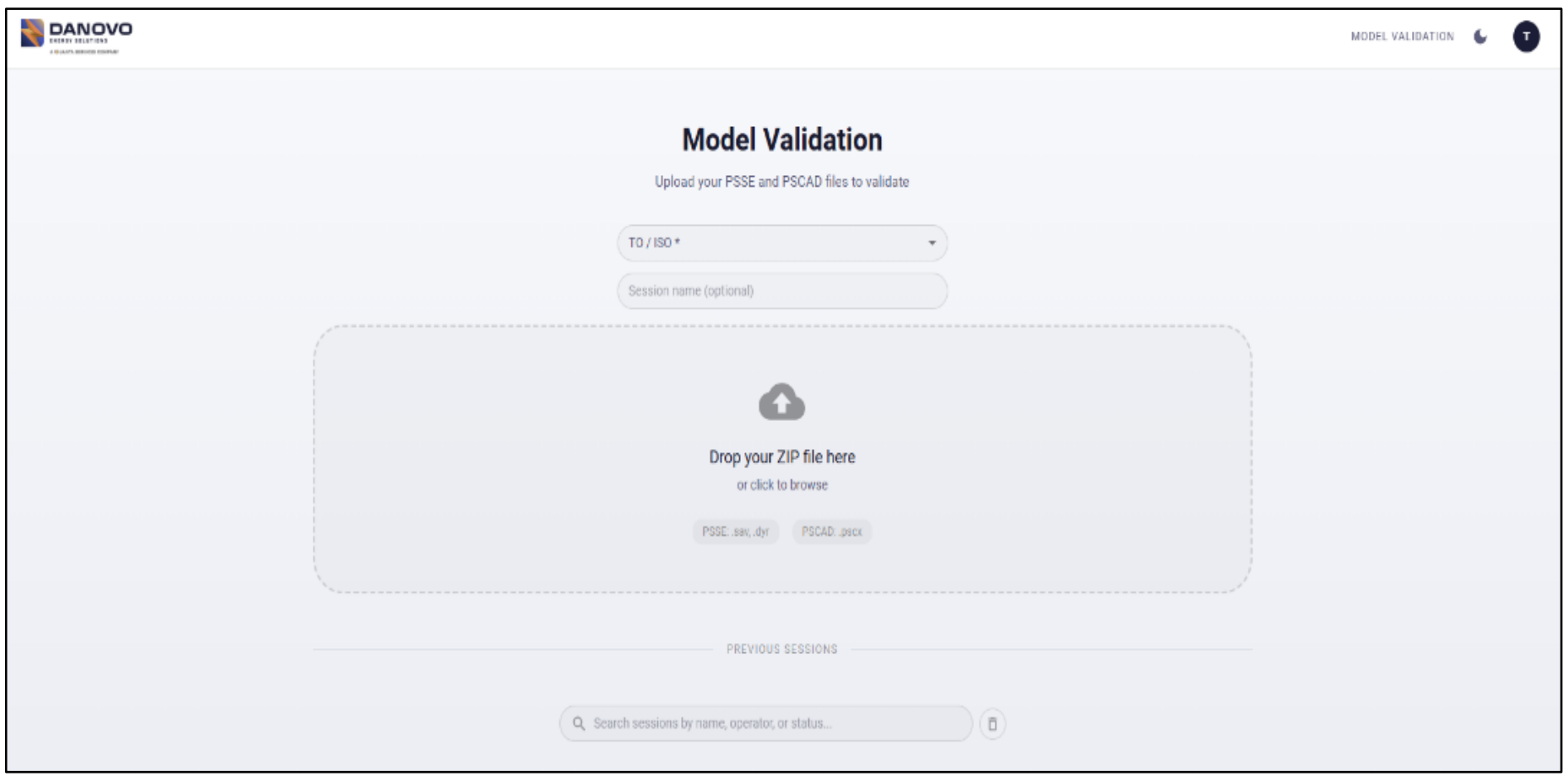

*Fig. 2. Model validation panel*

After submission, the reviewer configures the test through the framework’s test-configuration view (Fig. 3): the test name, test scenario, test type, test profile, and the simulator files within the bundle to be exercised.

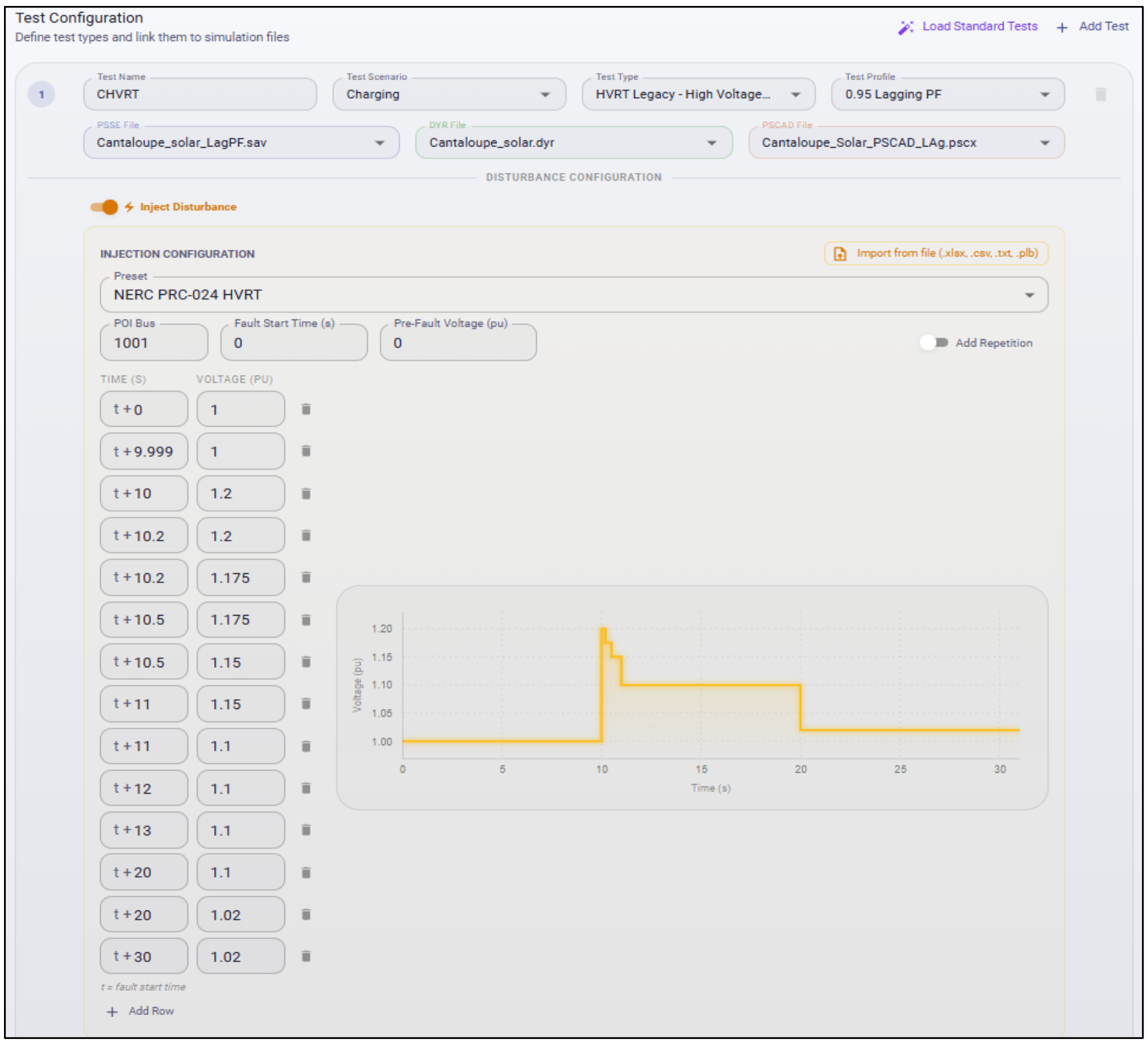

*Fig. 3. Test configuration panel*

Once both simulators have completed running, the framework presents the results summary panel (Fig. 4). The comparison agent produces a narrative summary identifying the observations of the run: ride-through confirmed with no tripping, peak POI voltage, reactive-power absorption at the inverter sub-units in PSS/E, plant-level absorption in PSCAD, stable real-power output, and smooth voltage recovery.

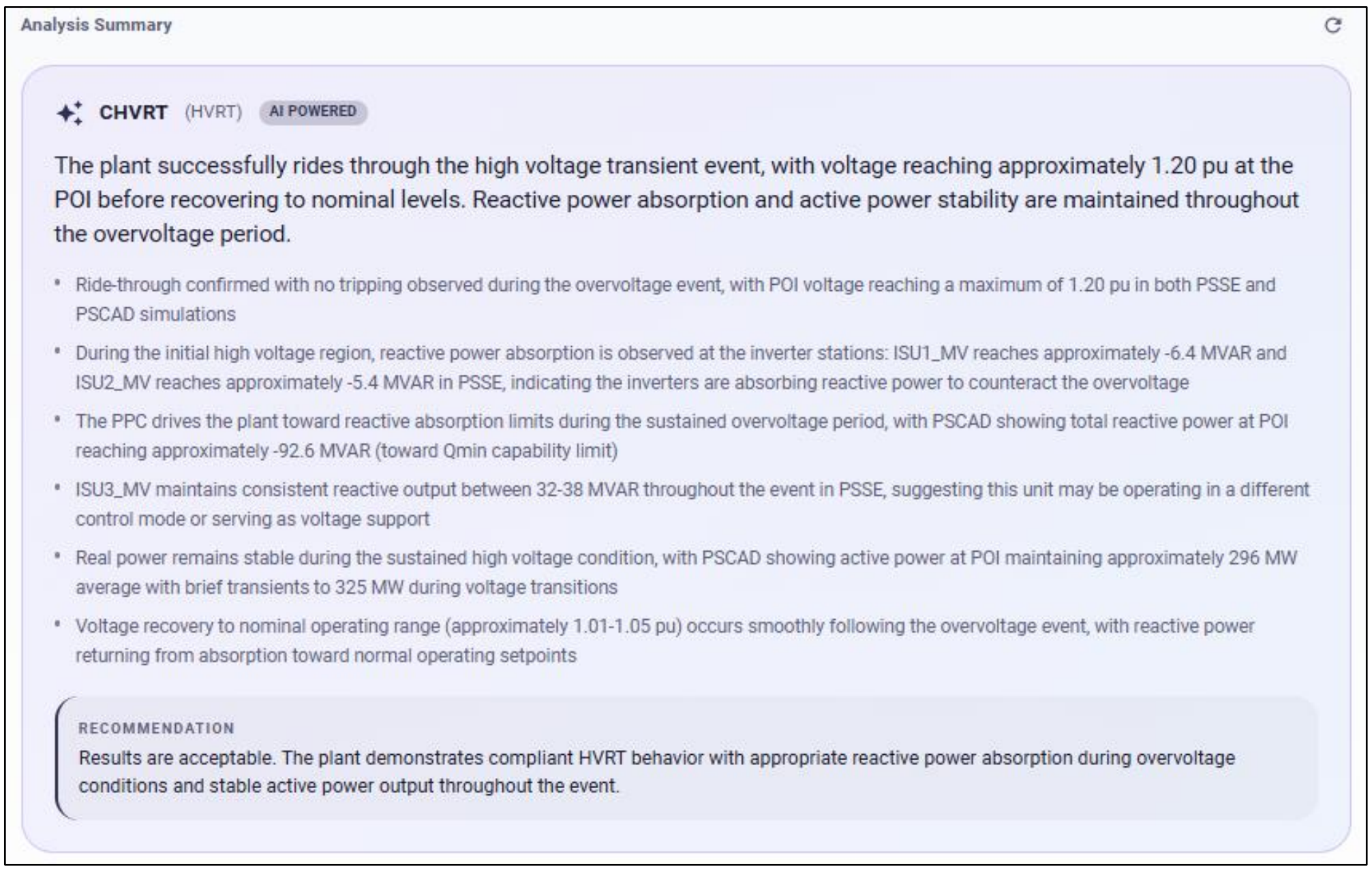

*Fig. 4. AI Results summary panel*

PSS/E’s POI channel and PSCAD’s *Vpoi_AMS* channel are overlaid through the staged HVRT profile and agree within less than 1% across the full envelope. The comparison agent verdict is *PASSES*, and the deterministic correlation and RMSE metrics satisfy the 2% voltage threshold (Fig. 5).

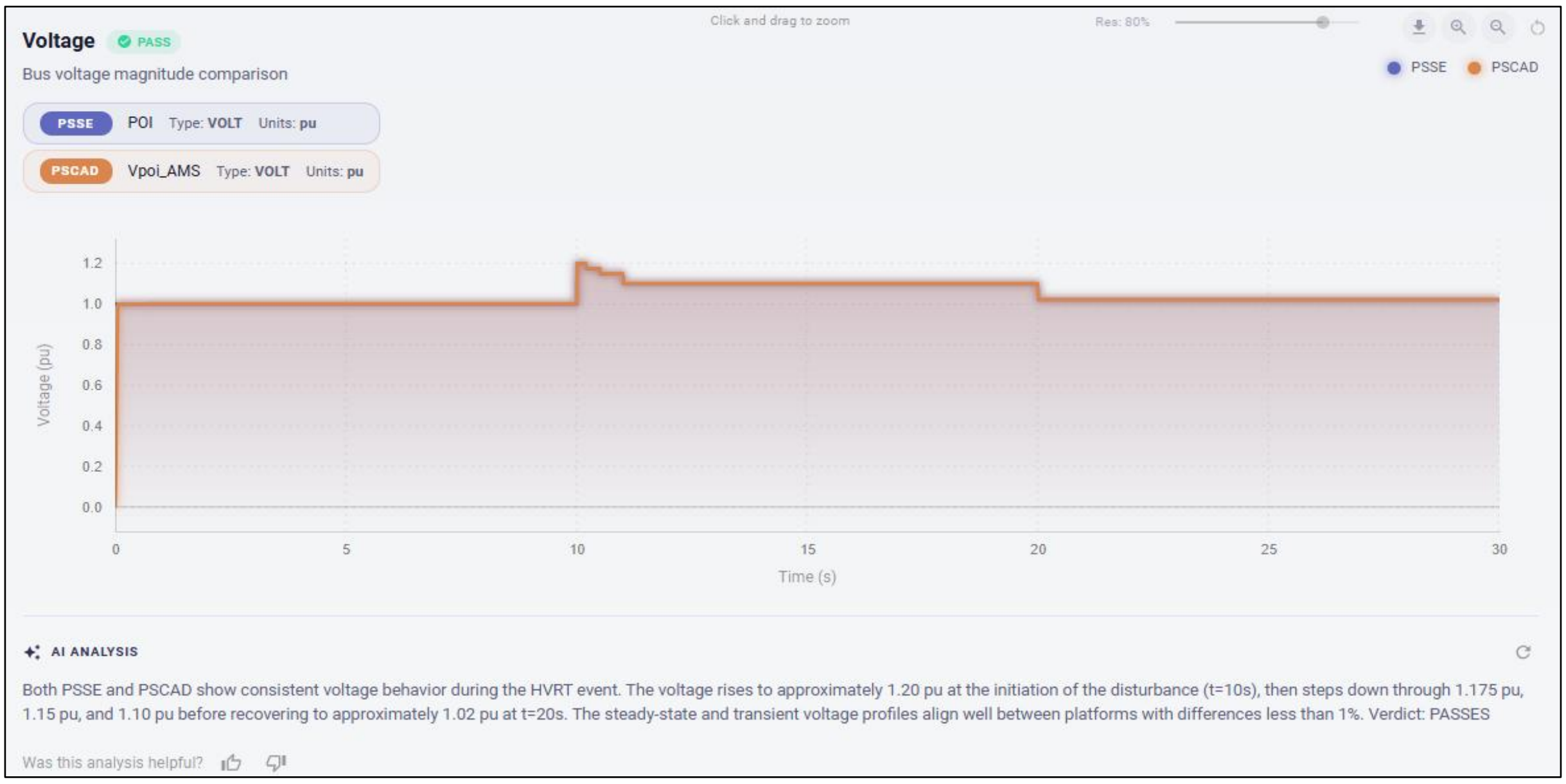

*Fig. 5. POI voltage comparison*

PSS/E’s *P TIE LINE 1001 TO 1000 CKT 1* and PSCAD’s *Ppoi_AMS* agree pre-event at ≈ 300 MW. During the overvoltage transient, PSS/E spikes to 357 MW while PSCAD peaks at 325 MW, a transient deviation of ≈ 9%, within the framework’s 10% transient tolerance for active power. Through the sustained overvoltage region, the two settle to 341 MW (PSS/E) and 319 MW (PSCAD) and reconverge to 300 MW after recovery. The comparison agent’s verdict is *PASSES*, and the steady-state alignment is judged acceptable (Fig. 6).

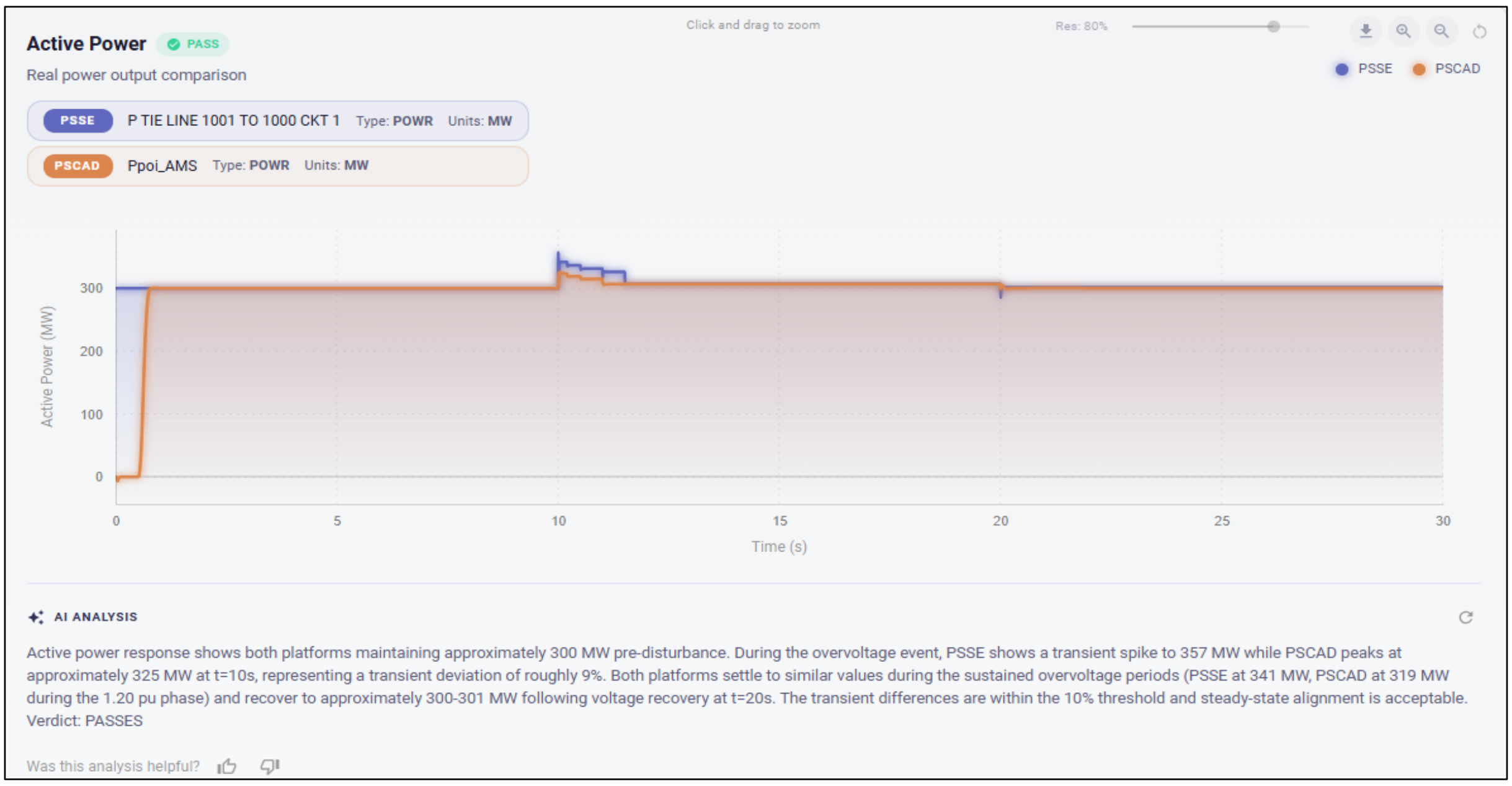

*Fig. 6. POI active power comparison*

The reactive-power output channels track closely across the disturbance sequence. PSS/E’s *Q TIE LINE 1001 TO 1000 CKT 1* begins near –98 MVAR and transitions through the successive voltage steps to approximately –249 MVAR, 230 MVAR, and –211 MVAR, while PSCAD’s *Qpoi_AMS* follows the same trajectory with the dynamic oscillations expected of the electromagnetic transient (EMT) model, settling to comparable levels after each step. Once the profile returns to steady state beyond $t = 20\ s$, the two channels converge to –97 MVAR (PSS/E) and –98 MVAR (PSCAD), well within the reactive-power tolerance. The comparison agent’s verdict is *PASSES* (Fig. 7).

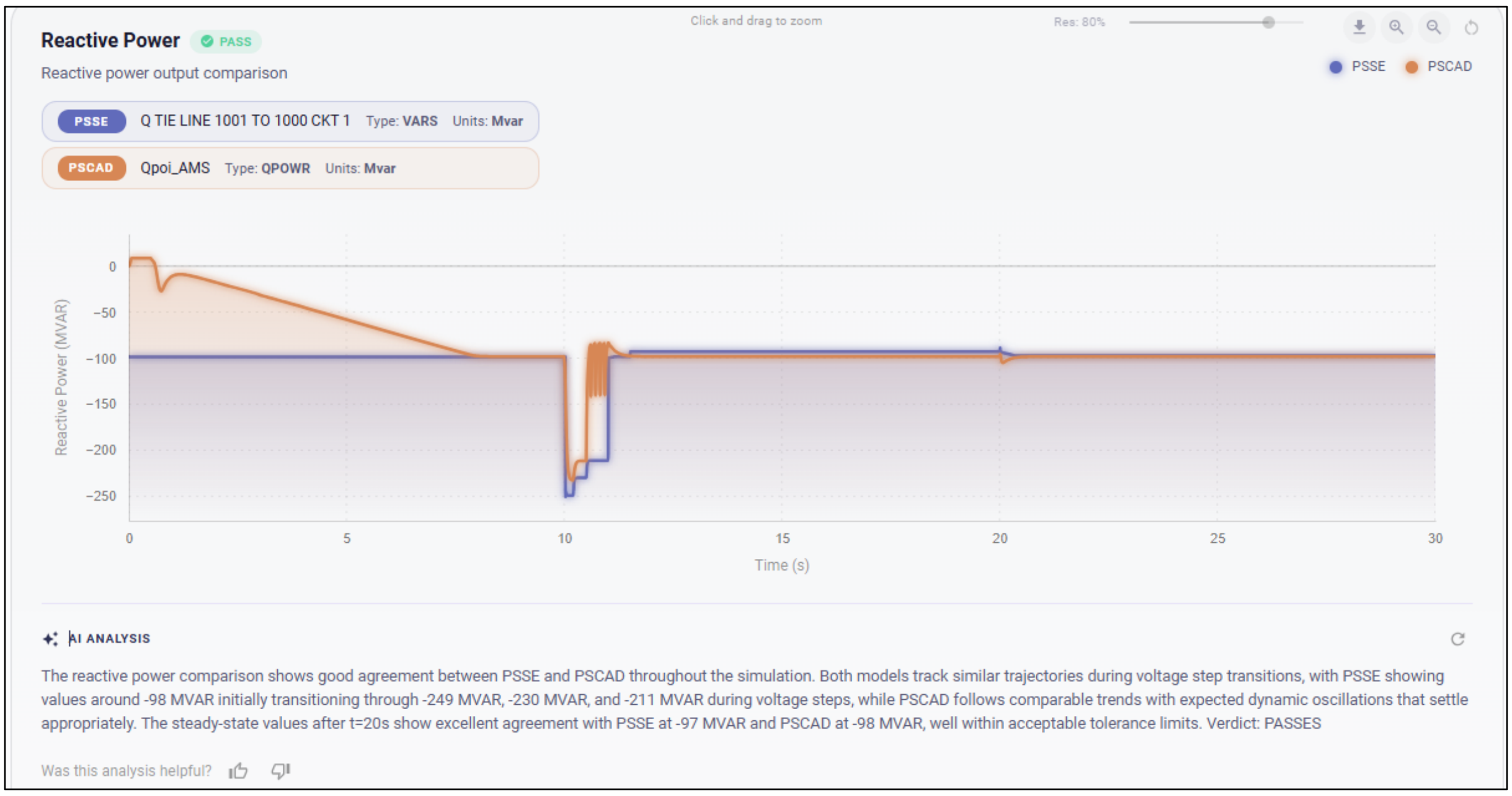

*Fig. 7. Reactive power output comparison: PASS*

The reactive power channels exhibit significant disagreement. At $t = 10\ s$, PSS/E’s *Q TIE LINE 1001 TO 1000 CKT 1* briefly spikes to 135 MVAR before dropping to near zero, consistent with the plant hitting its $Q_min$ limit as the PPC drives the response. PSCAD’s *Qpoi_AMS* shows the opposite behavior: immediate absorption to approximately -92 MVAR. Through the sustained overvoltage, the two diverge in sign. The comparison agent identifies this as “opposite reactive-power behavior during the HVRT event, with PSCAD correctly showing absorption to counteract the high voltage, while PSS/E shows minimal response” and returns *FAILS* (Fig. 8).

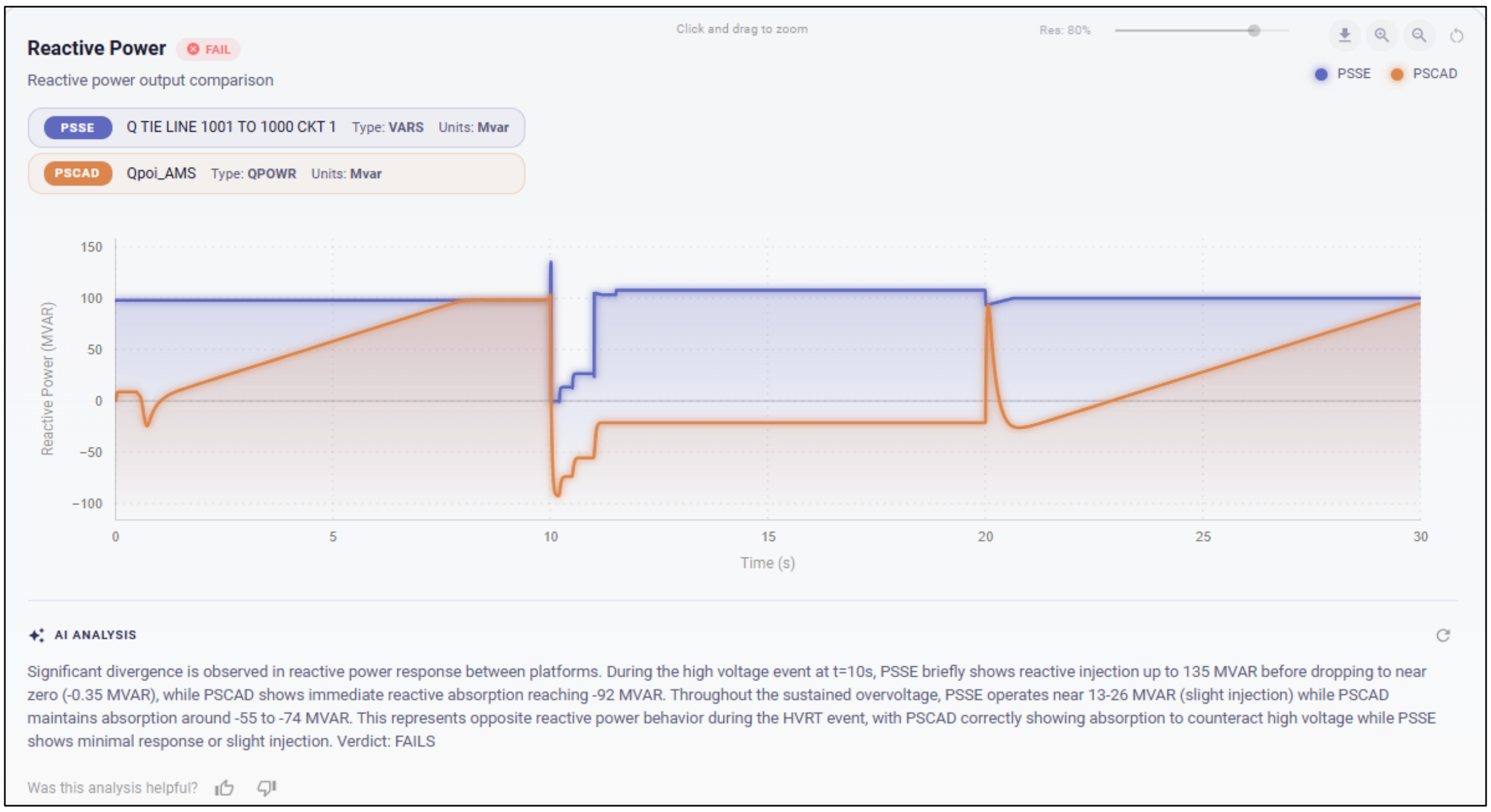

*Fig. 8. Reactive power output comparison: FAIL*

PSS/E’s *POI frequency* channel and PSCAD’s *Fpoi_AMS* channel remain within 0.01 Hz of nominal throughout the event. The comparison agent identifies the transient excursions of approximately 0.005 Hz at the voltage-step boundaries as “well within the framework’s 0.5 Hz transient and 0.1 Hz steady-state thresholds” and returns *PASSES* (Fig. 9).

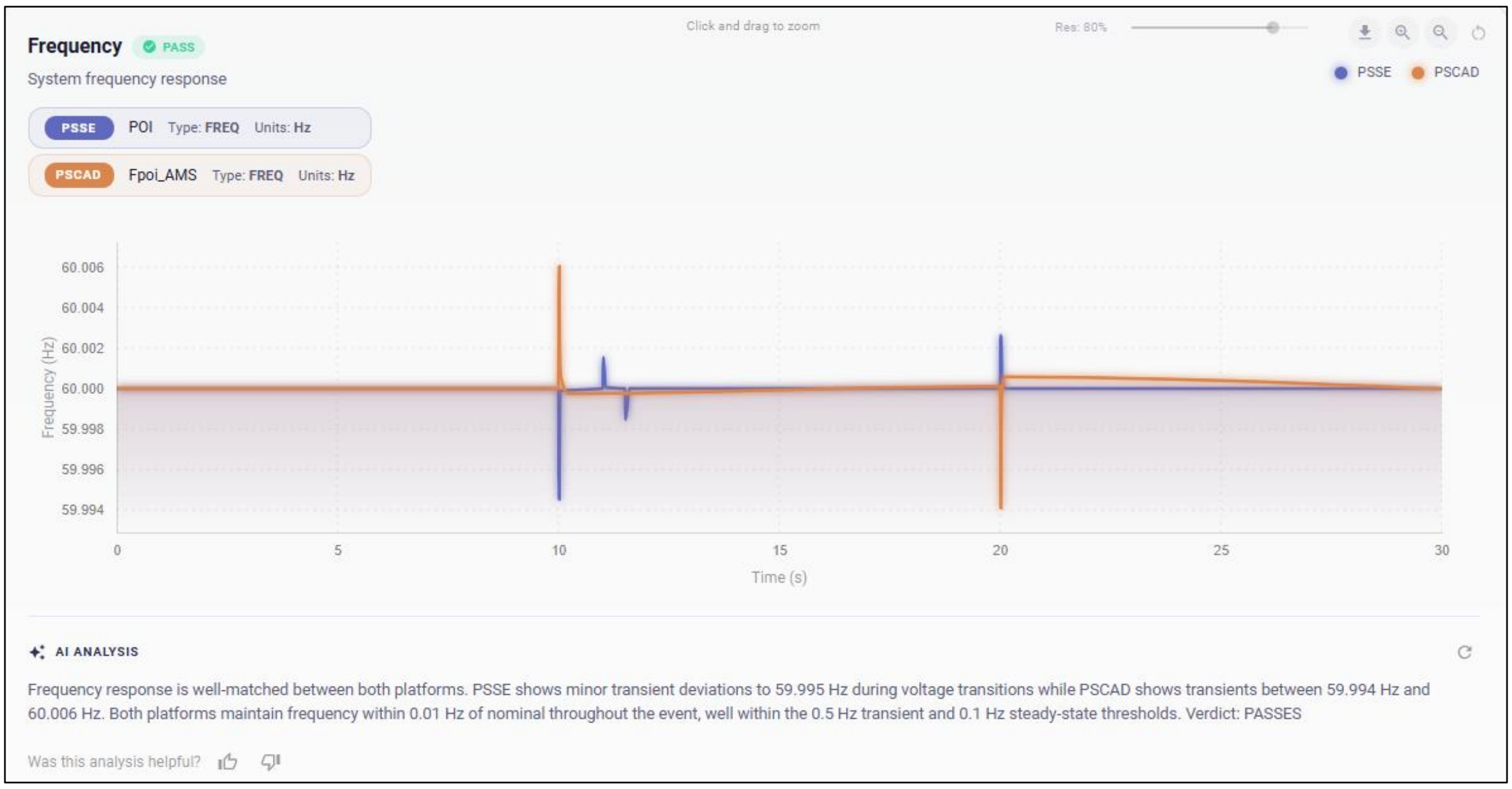

*Fig. 9. POI frequency comparison*

## Agentic AI loop

The four-channel panels of Figs. Fig. 5–Fig. 9 each carry a per-channel verdict from the agent. The full agentic loop for a single submission proceeds as follows:

- **Comparison agent:** The agent produces two artifacts: the aggregate summary shown in Fig. 4 and the per-channel reasoning that appears beneath each of the panels in Figs. Fig. 5–Fig. 9. Both artifacts are grounded in the deterministic metrics from Stage B and persisted against the session identifier.
- **Summary agent:** In parallel, the summary agent produces a compact technical summary that captures the aggregate outcome and any binding non-compliances in a single paragraph for the audit record.
- **Q&A agent:** After the run is completed, the reviewer can query any per-channel result interactively. Because the Q&A agent uses the same aligned channel set and metric record as the comparison agent, questions are answered from the same evidence base that produced the original verdicts.

## Downloadable Report

Once the reviewer is satisfied with the aggregate verdict, the system packages the run into a downloadable report. The report includes the test configuration (Fig. 3), the aggregated narrative summary and recommendations (Fig. 4), each per-channel comparison figure with its accompanying agent reasoning (Figs. Fig. 5–Fig. 9), the numerical metric table, and the final fused verdict with confidence level. The reviewer can edit the report to add engineering context, annotate figures, or record the reasoning behind an override. The underlying framework artifacts persisted in the session record remain immutable. The generated report is suitable for direct inclusion in the ISO/RTO interconnection submission package.

# DISCUSSION

The framework’s primary contribution is structural rather than algorithmic. The numerical metrics it computes are the same metrics engineers already use during manual MQT review. The aggregate verdict produced by the comparison agent is an organizing layer that surfaces the salient observations, isolates the binding non-compliances, and produces a draft acceptance narrative. The confidence-fusion weights are deliberately conservative defaults, as a strong LLM verdict that contradicts the deterministic evidence cannot push the final confidence above what the numerical evidence supports on its own. These are values, not principles, and should be empirically tuned against a corpus of human-graded MQT reviews. The implications of this design extend beyond engineering efficiency. By collapsing those handoffs into a single auditable workflow, the framework shifts the focus of engineering effort from mechanical reproduction toward interpretation: the reviewer reads the comparison agent’s narrative summary and overrides where engineering context demands, rather than re-creating per-channel overlays by hand. At the scale of the present North American interconnection queue, even a modest per-submission saving translates into meaningful capacity returned to the engineering workforce. The longer-term implication is that AI-assisted validation can serve as a structured first-pass peer reviewer for every IBR. The goal is not to replace the engineers, but to give each submission a consistent, audited initial review that downstream regulatory inspection can verify.

# LIMITATIONS

Several limitations of the current framework are acknowledged. The threshold defaults are ERCOT-aligned. Adaptation to other ISO and RTO frameworks requires per-ISO threshold sets and, in some cases, additional test types not implemented. The confidence-fusion weights are not yet empirically calibrated, and the comparison agent’s interpretive verdict reflects the engineering judgments encoded in its system prompt rather than a measured consensus of the broader reviewer community. Near-term priorities follow directly: expansion of the ISO/RTO threshold catalogue, broader generation-technology coverage, enrichment of the alignment dictionary, empirical calibration of the fusion weights, and tighter integration with the interconnection submission package.

# CONCLUSION

This paper has presented the AIMS Model Validation Framework, an AI-assisted tool that automates the ERCOT MQT Suite for IBR interconnection submissions. The framework implements a four-stage pipeline: deterministic channel alignment at the POI, deterministic numerical metric computation against ERCOT-aligned thresholds, multi-agent AI analysis on the resulting structured evidence, and bounded confidence fusion. The architectural separation between the deterministic and the LLM stages directly addresses the failure modes that would otherwise disqualify general-purpose LLM use from a regulated interconnection workflow. The example worked in the Results section demonstrates the pipeline end-to-end on a representative HVRT case, producing a coherent aggregate verdict while preserving the per-channel deterministic evidence that identifies the reactive-power divergence as a non-binding mismatch in this test context.

The broader implication is that AI-assisted MQT, structured as described in this paper, can serve as a consistent first-pass reviewer for every IBR submission entering the interconnection process. The framework does not replace the engineer, as it shifts the focus of effort from mechanical reproduction toward interpretation, and gives each submission an audited, reproducible initial review that downstream regulators can inspect. Near-term work centers on expanding the ISO/RTO threshold catalogue beyond ERCOT, empirically calibrating the confidence-fusion weights against a multi-reviewer corpus, and tighter integration with the broader interconnection submission package. At the present scale of the North American interconnection queue, structured tools of this kind are no longer optional. Rather, they are how the model-validation bottleneck stops growing.